\documentclass{iopjournal}

\begin{document}

\articletype{Paper} 

\title{Droplet-mediated chip entrapment: from capture to stable position}

\author{Zohreh Farmani$^{1,*}$, Massimo Mastrangeli$^2$ and Marcel Tichem$^1$}

\affil{$^1$Department of Precision and Microsystems Engineering, Delft University of Technology, 2628 CD Delft, The Netherlands.}

\affil{$^2$Department of Microelectronics, Delft University of Technology, 2628 CD Delft, The Netherlands.}

\affil{$^*$ Author to whom anycorrespondence should be addressed.}

\email{z.farmani@tudelft.nl, m.mastrangeli@tudelft.nl, m.tichem@tudelft.nl}


\begin{abstract}
Capillary chip self-alignment based on the restoring forces generated by an established liquid bridge has been extensively studied, whereas the preceding entrapment stage, in which a freely released chip first interacts with and is captured by the liquid interface, remains comparatively less explored. Here, we investigate how droplet geometry and initial chip position relative to the droplet govern the transition from dynamic capture to stable entrapment. Experiments reveal a bounded range of droplet heights for stable entrapment: insufficient liquid volume results in incomplete wetting and chip--receptor contact, whereas excessive liquid volume promotes persistent chip tilting. Within the stable regime, both the wetting time and alignment time increase with droplet height, showing that smaller droplets within the stable-entrapment regime enable faster entrapment. The initial chip position also influences the capture process: increasing lateral offset modifies the transient response and reduces the recovery toward an aligned final state, demonstrating that stable entrapment is governed not only by droplet geometry but also by how the chip initially contacts the liquid interface. A reduced two-dimensional multiphysics model provides qualitative insight into the transient redistribution of the liquid interface and pressure during capture and relaxation. Together, the results show that controlling both droplet geometry and the initial chip presentation is important for achieving stable and rapid chip entrapment, providing practical design guidelines for high-throughput capillary microassembly.
\end{abstract}

\section{Introduction}

Capillary self-alignment (CSA) has been proposed as a key strategy for precise and autonomous microchip placement in next-generation microassembly and packaging technologies~\cite{srinivasan2002fluidic,park2024optimizing,morris2005self}. As the dimensions of electronic components continue to shrink, there is a growing need for scalable, accurate, and self-correcting assembly methods. Conventional pick-and-place systems commonly rely on vacuum nozzles to pick, transport, and place individual components, involving direct mechanical interaction between the handling tool and the chip. Liquid-mediated assembly provides a complementary approach in which capillary forces can passively correct placement errors through surface-energy minimization~\cite{sato2003self,dubey2016fine}.

CSA is particularly effective when the characteristic length of the liquid meniscus is smaller than the capillary length, such that surface tension dominates over gravitational effects~\cite{white1987macroscopic}. When a component is coupled to a receptor through a liquid interface, displacement from the equilibrium configuration deforms the meniscus and generates restoring forces and moments that drive the component toward a lower-energy state~\cite{mastrangeli2017surface}. Reliable control of the liquid geometry is therefore important for reproducible self-alignment. This has been achieved using patterned wetting contrasts~\cite{chang2011rh,arutinov2014plane,arutinov2012capillary,chang2012surface} and geometrically defined receptor edges~\cite{chang2014low,tsai2007self,chang2011self,arutinov2015capillary}, which localize the liquid and control the resulting meniscus geometry.

A broad range of CSA strategies has been demonstrated, from millimeter-sized chips~\cite{terfort1997three,xiao2016heterogeneous,arutinov2012capillary,chang2015self} to wafer-level systems~\cite{walker2023self,arutinov2014plane}, and on both rigid~\cite{arutinov2012capillary} and compliant substrates~\cite{chang2016capillary}. Water is frequently used because of its high surface tension, while adhesives and molten solders extend the concept to permanent bonding and electrically conductive interconnections. Other approaches, including microscopic rain-induced transport~\cite{chang2015self} and evaporation-assisted alignment~\cite{chang2016capillary}, have further demonstrated how liquid-mediated forces can transport and position components over distances exceeding the initial alignment range.

These studies have established the restoring behavior of liquid-mediated self-alignment once the component and liquid interface are coupled. The preceding entrapment stage introduces a different dynamic problem. Here, the chip is initially separated from the droplet and is released toward the liquid interface. Stable entrapment must therefore first be established through the transient interaction between the approaching chip and the droplet before capillary restoring forces can drive the final alignment. During this stage, the chip and receptor become wetted, the liquid interface deforms and redistributes, and the chip continues to translate and rotate. The initial position of the chip relative to the droplet, including its vertical separation and lateral offset, can therefore influence the formation of the liquid-mediated state and the subsequent alignment. This capture process is related to the dynamic component--liquid interactions encountered in stochastic fluidic self-assembly~\cite{park2014first}, but here the release conditions and droplet geometry are controlled to examine the transition from initial capture to stable entrapment.

Several modeling approaches have been developed to describe capillary self-alignment. Models based on meniscus deformation~\cite{gao2013self} and \textit{Surface Evolver} calculations~\cite{berthier2015stabilization,berthier2010self,berthier2013capillary} have provided detailed descriptions of equilibrium interface shapes, restoring forces and moments, and the effects of liquid volume, geometry, and contact angle on the final configuration. These quasi-static approaches have established an important framework for understanding the equilibrium and stability of capillary-aligned components.

Dynamic models have subsequently extended this description to the transient motion of the component and liquid interface. Early frameworks by van Veen~\cite{van1999analytical} and Meurissee and Cuerry~\cite{meurisse2006squeeze} introduced one-dimensional coupled descriptions of translational and vertical motion, while Lambert et al.~\cite{lambert2010spectral} developed a model for horizontal alignment. Valsamis et al.~\cite{valsamis2013vertical} subsequently used an axisymmetric finite-element formulation to investigate vertical dynamics. More recently, Chafai et al.~\cite{chafai2021two} developed one- and two-dimensional finite-element models capable of resolving horizontal and vertical motion together with chip tilting. These models successfully describe transient capillary-driven oscillations, damping, and self-alignment and provide important insight into the coupled dynamics of an established liquid-mediated connection.

In such finite-element descriptions, an Arbitrary Lagrangian--Eulerian (ALE) formulation is commonly used, in which the fluid equations are solved in an Eulerian description while the computational mesh deforms with the moving solid boundaries. This approach efficiently resolves the coupled motion of the liquid and component as long as the interface topology remains compatible with the deforming computational domain. The entrapment problem considered here introduces an additional stage: the chip and receptor are initially separated by air, and the liquid-mediated connection develops dynamically as the released chip contacts the droplet, wets the surfaces, and deforms the interface. Modeling this stage therefore requires resolving the evolution from initially separated bodies through wetting and liquid redistribution to the subsequent entrapped configuration.

In this work, we investigate droplet-mediated chip entrapment from initial release to the final captured state. Square silicon chips are released from controlled positions above water droplets supported on shape-matching receptors, allowing the influence of droplet geometry and initial chip placement to be examined systematically. Experiments are used to determine the conditions leading to stable entrapment and to quantify the associated wetting time ($t_w$) and alignment time ($t_a$). Particular attention is given to the dynamics within the stable-entrapment regime, where smaller droplets substantially reduce both the wetting and alignment times. Initial lateral offset is additionally varied to determine how the initial chip position relative to the droplet affects capture and the subsequent recovery toward an aligned state. The experiments are complemented by a reduced two-dimensional multiphysics finite-element model that provides qualitative insight into the transient interface and pressure redistribution during capture and relaxation. Together, the results establish how both droplet geometry and initial capture conditions govern not only whether stable entrapment is achieved, but also how rapidly the chip reaches its final state, providing design guidelines for reliable and fast droplet-mediated microassembly.

\section{Methodology}
\subsection{Experiments}

\begin{figure}
    \centering
    \includegraphics[width=0.7\linewidth]{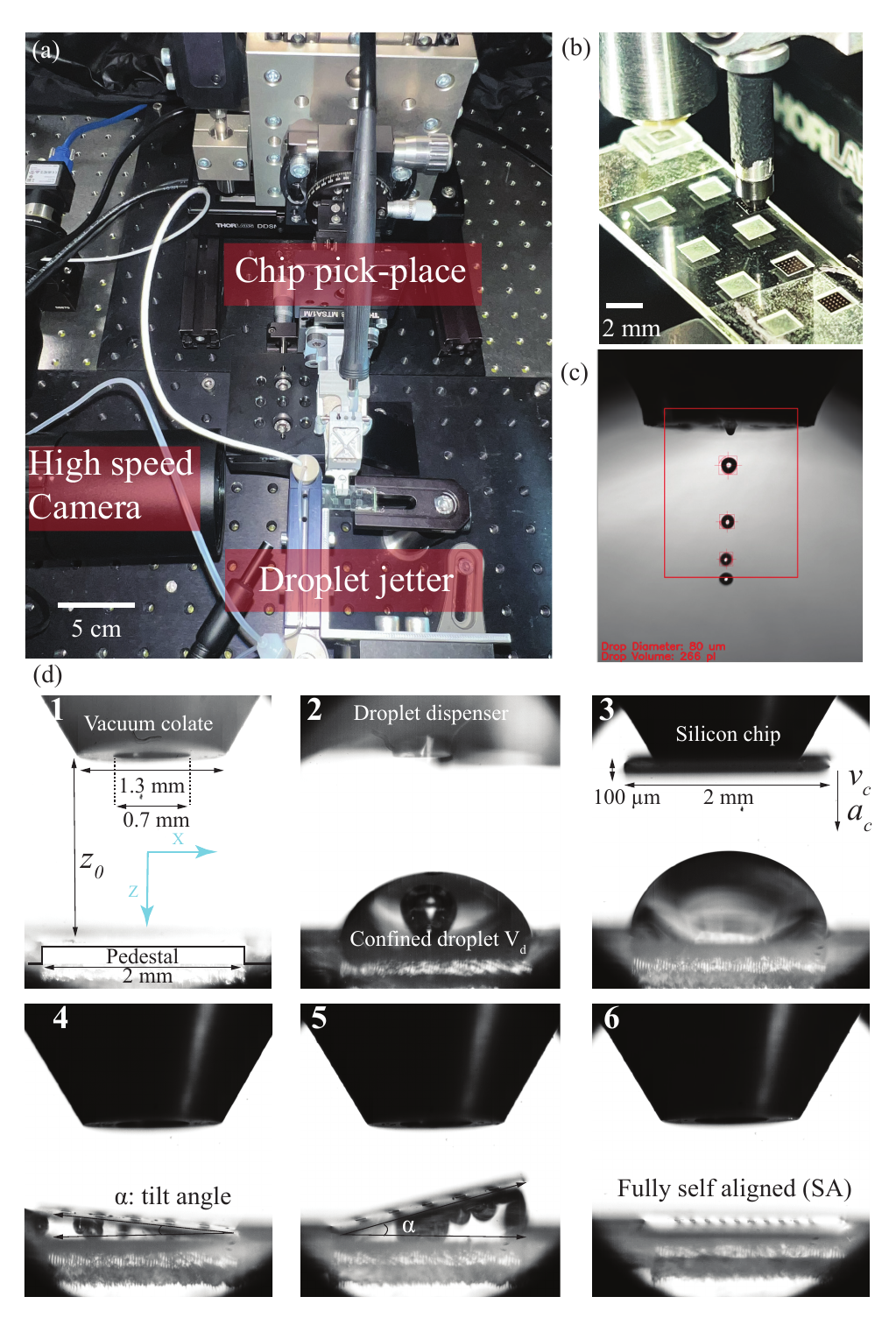}
    \caption{(a) Experimental setup for microchip entrapment.  
(b) Vacuum-based nozzle holding the chip.  
(c) Droplets in flight during dispensing using the Microdrop MD-E-5000 system.  
(d) Sequential steps of the experiment: empty pedestal receptor, droplet deposition, chip holding, and chip release. The bottom row shows three examples of the final chip configurations.
}
    \label{fig:setup}
\end{figure}

Fig.~\ref{fig:setup}a shows the experimental setup for the chip entrapment experiments, comprising a chip pick-and-place system, a droplet jetter, and a high-speed camera. The chip is handled using a vacuum gripper (Fig.~\ref{fig:setup}b) to control its initial lateral offset $x$ and in-plane rotation $\theta$. The entire process---chip release, chip entrapment by droplet, and final alignment---is recorded at high speed. Droplets are generated using a Microdrop MD-E-5000 system with a $50~\mu$m nozzle, producing single droplets of $\sim 200~\mathrm{pl}$ volume and $70~\mu$m diameter (Fig.~\ref{fig:setup}c). 
The experiment (Fig.~\ref{fig:setup}d) begins with depositing a droplet of volume $V_d$ onto a square receptor site with sidelength of 2~mm. A $100~\mu$m-thick shape-matching silicon chip is then released onto the droplet via the vacuum tool, traveling with speed $v_c$ and acceleration $a_c$, and impacting the droplet with velocity $U$.
The final chip pose is then recorded (Fig.~\ref{fig:setup}d, bottom row).

\begin{figure}
    \centering
    \includegraphics[width=0.7\linewidth]{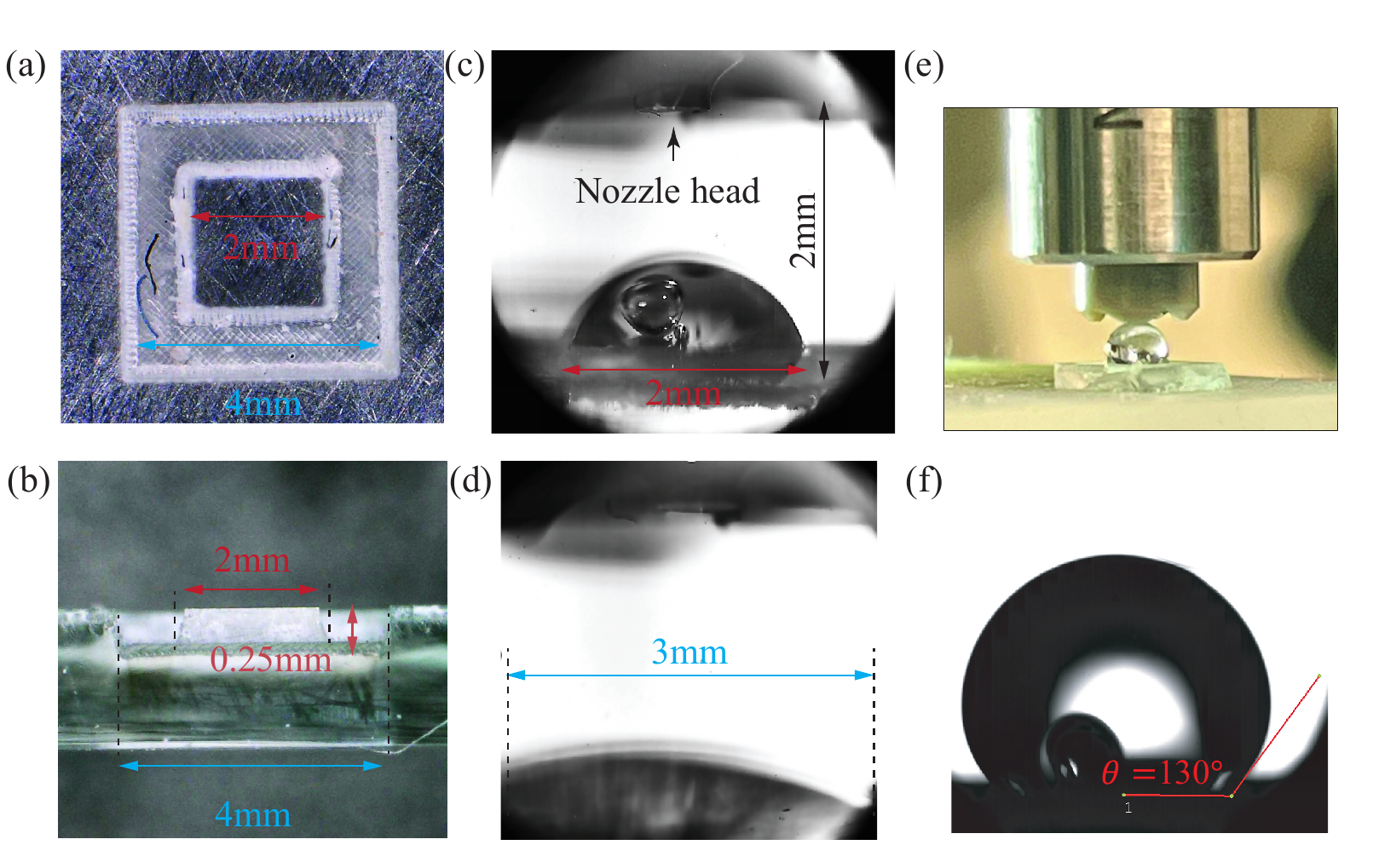}
    \caption{Glass pedestal and droplet deposition. (a) Top view (2~mm cut), (b) side view (0.25~mm ridge), (c) 700~nL droplet confined on pedestal, and (d) on flat glass. Maximum volume of pinned droplet at (e) dispenser nozzle with 1~mm nozzle-to-receptor distance, and (f) maximum pinned droplet contact angle $\theta=130^\circ$. }

    \label{fig:pedestal}
\end{figure}

The receptors consist of microfabricated glass pedestals patterned using a femtosecond laser micromachining system. The pedestals have square shape and surface area matching those of the chips, and feature sharp edges along the perimeter (Fig.~\ref{fig:pedestal}) to confine the droplets and ensure consistent and reproducible liquid deposition~\cite{tsai2007self,wang2019effect}. Solid edges rely on Gibbs' inequality to enhance contact line pinning~\cite{dyson1988contact}. Gibbs' inequality defines the allowable range of apparent contact angles at an edge as
\begin{equation}
\theta_{\mathrm{0}} \leq \theta
\leq \theta_{\mathrm{0}} + (180^\circ-\Phi),
\label{Gibbs}
\end{equation}
where $\theta_{\mathrm{0}}$ is the intrinsic droplet contact angle at the surface, $\theta$ is the apparent contact angle at the solid edge and $\Phi$ is the geometrical angle of the solid edge.

In this work the working fluid was deionized water. 
The contact angle of water droplets on both the receptor and chip surface was approximately $40^\circ$. Using pedestals with $\Phi=90^\circ$, the maximum pinned contact angle achieved was $130^\circ$ based on Eq.~\ref{Gibbs} (Fig.~\ref{fig:pedestal}f). The pedestals were cleaned with Milli-Q water and isopropanol prior to use.

\subsubsection{Droplet volume}

Previous studies identified droplet volume as a key parameter governing stable
and robust CSA of chips presented in contact with droplets
~\cite{arutinov2012capillary,chang2016capillary,chang2015self,berthier2010self}. Here we study the effect of droplet volume $V_d$ on alignment dynamics and
stabilization in capillary chip entrapment. $V_d$ was controlled in the range of 5 to 810~nL. 
Because the same liquid volume can correspond to different interfacial
geometries depending on confinement and wetting, the measured droplet height
$h_d$ was additionally used to characterize the liquid configuration.
The dimensionless droplet height is defined as \begin{equation}
h_d^*=\frac{h_d}{W_c},
\label{eq:hdstar}
\end{equation}
where $W_c=2$~mm is the chip width. Droplet volume is retained as the
experimentally controlled quantity, while $h_d^*$ is used to compare the
geometric confinement of the liquid relative to the chip size.


\subsubsection{Chip release mechanism}

Once the droplet was deposited, the chip was positioned at a controlled
initial height $z_0$ above the receptor. Because the relevant distance for
liquid impact is the separation between the chip and the droplet interface,
the initial chip--droplet gap was defined as
\begin{equation}
g_0=z_0-h_d,
\end{equation}
and normalized by the chip width as
\begin{equation}
g_0^*=\frac{g_0}{W_c}.
\label{eq:g0star}
\end{equation}
For the release-height experiments at $V_d=160$~nL
($h_d\simeq0.4$~mm), the measured initial chip heights
$z_0=0.5$--$1.8$~mm corresponded to
$g_0^*=0.05$--$0.70$.

The initial lateral misalignment was similarly normalized according to
\begin{equation}
x_0^*=\frac{x_0}{W_c},
\label{eq:x0star}
\end{equation}
where $x_0$ is the displacement of the chip center relative to the droplet
center. The investigated offsets extended up to $|x_0|=1$~mm,
corresponding to $|x_0^*|=0.5$.
 
The three dimensionless geometric parameters $h_d^*$, $g_0^*$, and $x_0^*$
therefore characterize the initial liquid confinement, vertical separation,
and lateral misalignment, respectively.

The final alignment outcome was quantified using the vertical edge-to-edge
height difference $\Delta z$ at the end of the experiment. To express the alignment
error relative to chip size, we define
\begin{equation}
\Delta z^*=\frac{\Delta z}{W_c}.
\label{eq:dzstar}
\end{equation}
For $W_c=2$~mm, the experimental criterion
$\Delta z<100~\mu$m corresponds to $\Delta z^*<0.05$ and is classified as
successful alignment, whereas $\Delta z^*>0.05$ indicates failed alignment.
The $100~\mu$m threshold is several times larger than the tracking uncertainty
(10--20~$\mu$m, see next Section) while remaining only 5\% of the chip width.

\subsubsection{Visualization and chip motion tracking}

\begin{figure*}
    \centering
    \includegraphics[width=0.9\linewidth]{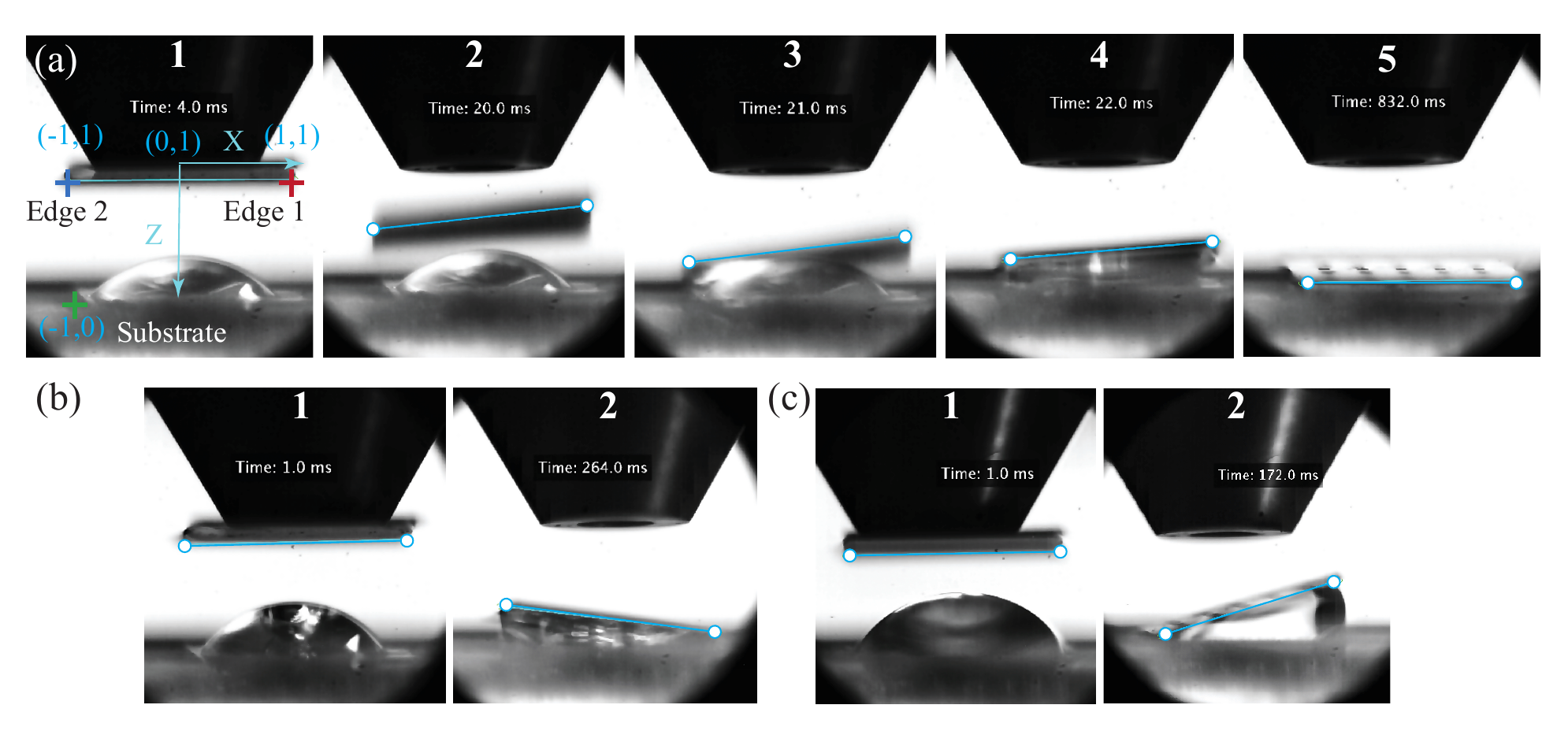}
    \caption{
Chip motion tracking methodology. 
(a) Tracking procedure showing the selection of the chip edges and receptor in the first frame, followed by the tracked trajectory (blue line) until the chip contacts the droplet and reaches a self-aligned configuration. 
(b) Example of tracking for a case with a small tilt angle. 
(c) Example of tracking for a case with a high tilt angle.
}

    \label{fig:tracking}
\end{figure*}

To analyze the motion, a custom MATLAB script was developed. In the first frame of each video, two chip corners (edges~1 and~2) were manually selected and tracked over time using MATLAB’s \texttt{vision.PointTracker} algorithm. Fig.~\ref{fig:tracking} illustrates the tracking workflow. Pixel coordinates were converted to physical units using a calibration factor of $0.0043~\mathrm{mm/pixel}$, which was extracted from images of a reference object with known dimensions. The receptor surface was defined as the reference horizontal plane ($z = 0$), enabling measurements of chip displacement relative to the base. In instances of tracking failure or sudden discontinuities, the tracker was manually reinitialized to maintain accuracy.  

The tracked positions were used to extract the chip’s time-resolved $x$ and $z$ coordinates, as well as the rotational angle $\alpha$ around the $z$ axis. From these data, the chip’s velocity, acceleration, and the resulting inertial forces were computed based on chip dimensions and the density of silicon. 
The effective tracking resolution was approximately $10$–$20~\mu\mathrm{m}$ per pixel.

For comparison of the transient responses, spatial coordinates were in turn
normalized by the chip width,
\begin{equation}
x^*=\frac{x}{W_c}, \qquad z^*=\frac{z}{W_c},
\end{equation}
and time was normalized by the capillary time scale,
\begin{equation}
t^*=\frac{t}{t_\sigma},
\qquad
t_\sigma=\sqrt{\frac{\rho_w W_c^3}{\sigma}}.
\label{eq:tstar}
\end{equation}
For water and $W_c=2$~mm, this gives $t_\sigma\approx10.5$~ms.
Dimensional times are retained in the experimental image sequences to
facilitate direct interpretation of the high-speed recordings.

\section{Experimental results}

In this section, the effects of liquid confinement, initial chip--droplet
separation, and lateral offset are examined using $h_d^*$, $g_0^*$, and
$x_0^*$, respectively. The transient chip motion is reported using the
normalized coordinates $z^*$ and $x^*$ and dimensionless time $t^*$, while
dimensional quantities are retained where they correspond directly to
experimentally controlled or measured values. The results are organized
according to the three principal geometric parameters and their effects on
entrapment dynamics and final alignment.

\begin{figure*}
    \centering
    \includegraphics[width=0.9\textwidth]{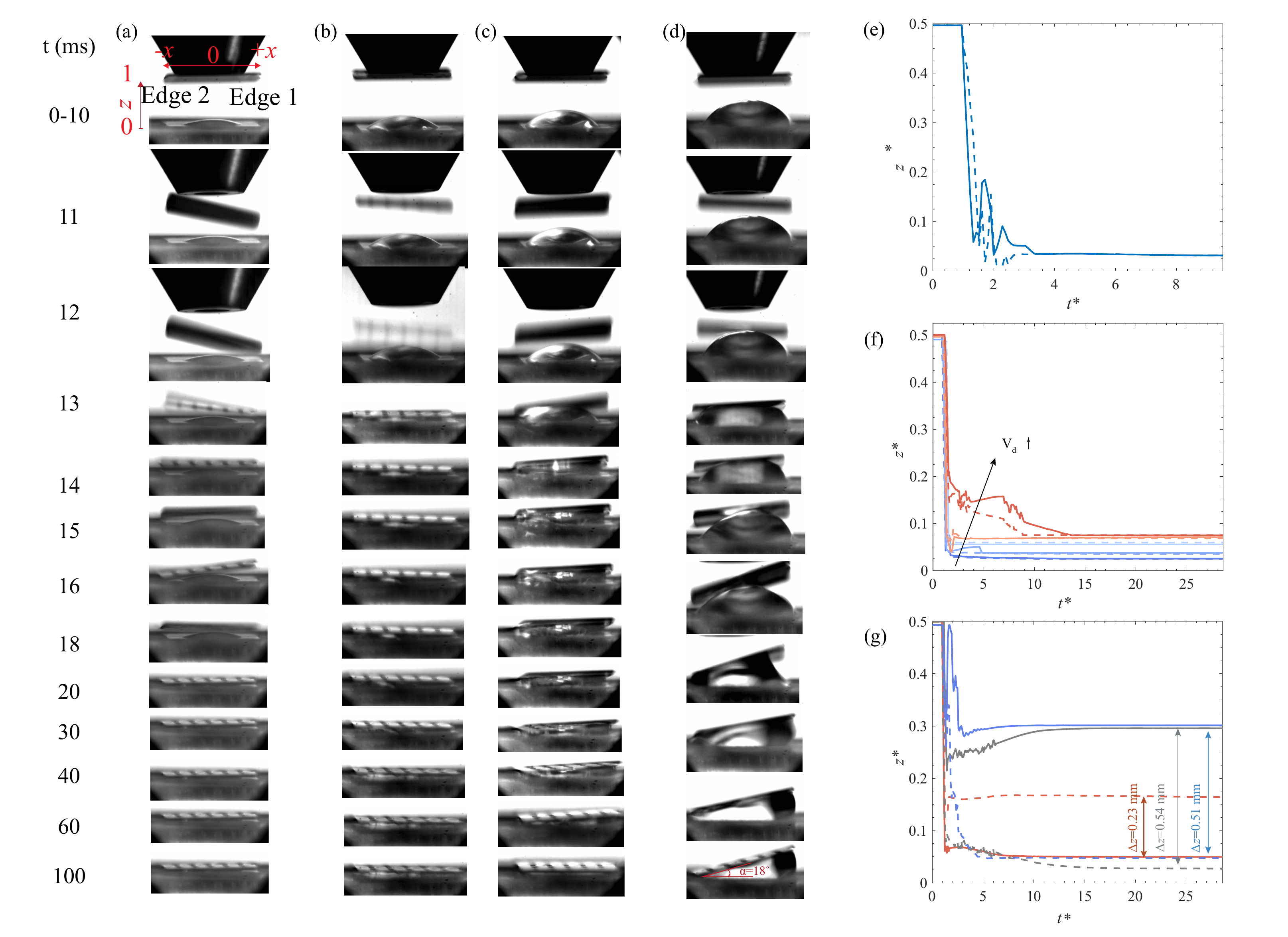}
    
   \caption{
Transient dynamics of chip release and entrapment on droplets of different
volumes $V_d$ at constant release height $z_0=1$~mm and zero lateral offset
($x_0=0$). Sequential experimental frames show
(a) $V_d=16$~nL ($h_d^*=0.110$),
(b) $V_d=80$~nL ($h_d^*=0.190$),
(c) $V_d=160$~nL ($h_d^*=0.210$), and
(d) $V_d=650$~nL ($h_d^*=0.300$), where
$h_d^*=h_d/W_c$ is the dimensionless droplet height and $W_c=2$~mm is the
chip width. The times indicated beside the image sequences are dimensional
experimental times measured from the onset of chip release.
Corresponding dimensionless vertical positions, $z^*=z/W_c$, are plotted
as a function of dimensionless time, $t^*=t/t_\sigma$, where
$t_\sigma=10.5$~ms is the capillary time scale, for
(e) $V_d=16$~nL ($h_d^*=0.110$) \protect\BlueOneline,
(f) $V_d=32$~nL ($h_d^*=0.150$) \protect\BlueTwoline,
$80$~nL ($h_d^*=0.190$) \protect\BlueThreeline,
$96$~nL ($h_d^*=0.195$) \protect\BlueFourline,
$128$~nL ($h_d^*=0.2$) \protect\RedThreeline, and
$160$~nL ($h_d^*=0.210$) \protect\RedTwoline, and
(g) $V_d=192$~nL ($h_d^*=0.265$) \protect\RedTwoline,
$480$~nL ($h_d^*=0.290$) \protect\Grayline, and
$650$~nL ($h_d^*=0.300$) \protect\BlueTwoline.
In all plots, the right and left edges of the chip are represented by solid
and dashed lines, respectively. The final edge-height differences,
$\Delta z$, indicated in (g) quantify the residual chip inclination after
entrapment.
}

    \label{fig:Vd}
\end{figure*}

Varying the deposited liquid volume changes the geometry of
the droplet relative to the chip. This effect is characterized here by the
dimensionless droplet height $h_d^*$. Increasing $h_d^*$ modifies the initial
wetting geometry, interfacial deformation, and liquid redistribution during
chip capture, leading to distinct entrapment regimes. Across the investigated
conditions, the chip undergoes release, liquid contact, transient
capillary--hydrodynamic motion, and eventual stabilization; however, the final
alignment outcome depends strongly on the initial liquid confinement
(Fig.~\ref{fig:Vd}).

\subsection{Regime 1: Insufficient liquid volume
($h_d^*\leq0.110$)}

At low liquid volume ($h_d^*\leq0.110$), the available liquid does not
consistently form a continuous supporting layer beneath the chip, and one or
both chip edges may interact directly with the receptor
(Fig.~\ref{fig:Vd}a). Partial wetting and solid--solid interaction hinder
smooth capillary-driven correction. The $z^*$ trajectories in
Fig.~\ref{fig:Vd}e consequently exhibit an abrupt descent followed by
pronounced oscillations. This regime is therefore characterized by
insufficient liquid-mediated entrapment rather than robust self-alignment.


\subsection{Regime 2: Stable entrapment
($0.135\leq h_d^*\leq0.210$)}

At intermediate droplet heights
($0.135\leq h_d^*\leq0.210$), sufficient liquid is available to maintain a
continuous liquid layer during capture and enable capillary-driven recovery
toward a stable entrapped state (Fig.~\ref{fig:Vd}b--c). Following liquid
contact, the chip undergoes transient motion before the two edge positions
converge toward a nearly horizontal equilibrium configuration. Within this
range, $\Delta z^*<0.05$, satisfying the experimental alignment criterion.

\begin{figure}
    \centering
\includegraphics[width=0.5\textwidth]{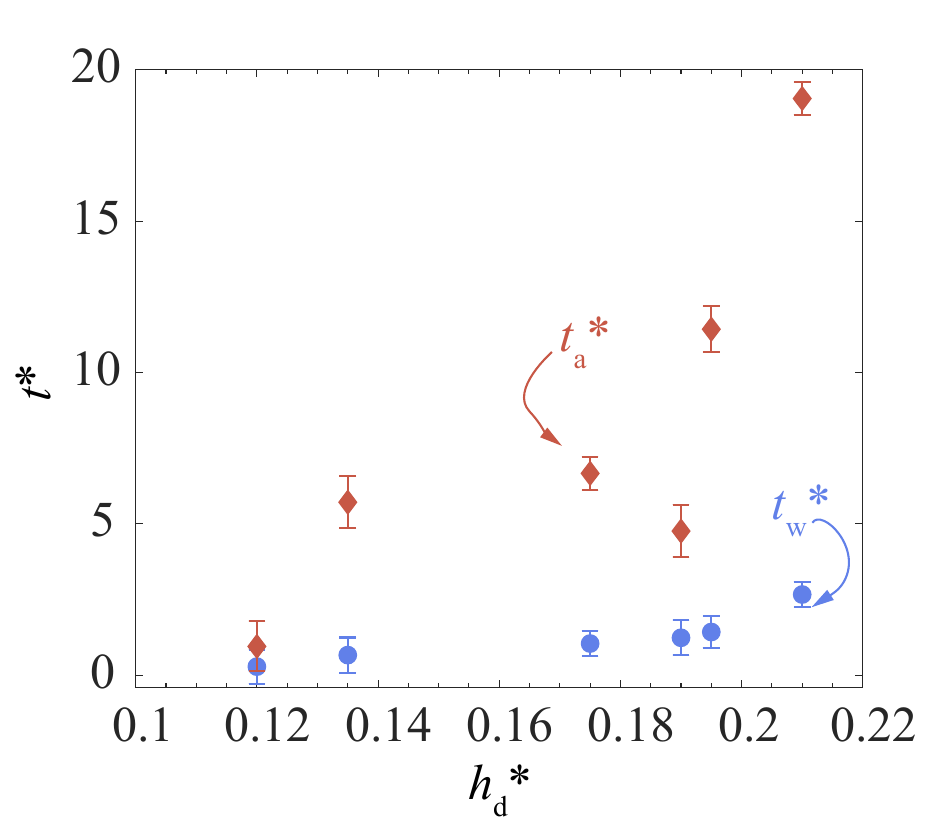}
    
  \caption{Dimensionless wetting time $t_w^*=t_w/t_\sigma$
\protect\textcolor{Blue2}{$\CIRCLE$} and alignment time
$t_a^*=t_a/t_\sigma$
\protect\textcolor{Red2}{$\CIRCLE$} as a function of the dimensionless
droplet height $h_d^*=h_d/W_c$, where $t_\sigma=10.5$~ms and
$W_c=2$~mm. Data points are represented as mean plus standard deviation values.}

    \label{fig:wettingtime}
\end{figure}

Importantly, stable entrapment does not imply comparable process speeds
throughout this regime. The wetting time, $t_w^*$, is defined as the time required for the liquid to spread over the chip surface, prior to its downward motion. The extent of wetting depends on the contact angle and available liquid volume, and complete wetting is not always achieved. The alignment time, $t_a^*$, is defined as the time required for the chip to reach its final aligned position. Both the dimensionless wetting time $t_w^*$ and alignment time $t_a^*$ generally increase with droplet height (Fig.~\ref{fig:wettingtime}). From the lower to the upper bound of the stable
regime, the absolute wetting time increases from approximately $3$ to
$28$~ms, while the alignment time increases from approximately $10$ to
$200$~ms. Thus, although stable entrapment is achieved across this range,
smaller droplet heights can reduce the wetting and alignment times by nearly
one and two orders of magnitude, respectively. This demonstrates that
droplet geometry governs not only whether stable entrapment is achieved, but
also how rapidly the chip reaches its aligned final state.

\subsection{Regime 3: Excess liquid volume
($h_d^*\geq0.265$)}

At high liquid volume ($h_d^*\geq0.265$), the chip frequently settles
in a persistently tilted configuration (Fig.~\ref{fig:Vd}d). The
$z^*$ trajectories in Fig.~\ref{fig:Vd}g show that the two chip edges relax
toward different final heights, producing a finite residual alignment error.
For example, increasing $h_d^*$ from approximately 0.265 to 0.300 increases
the measured edge-height difference from approximately
$\Delta z=0.23$~mm to $0.51$~mm, corresponding to
$\Delta z^*\approx0.12$ and $0.26$, respectively. Both values exceed the
successful-alignment criterion $\Delta z^*=0.05$.

\begin{figure}
    \centering
\includegraphics[width=1\textwidth]{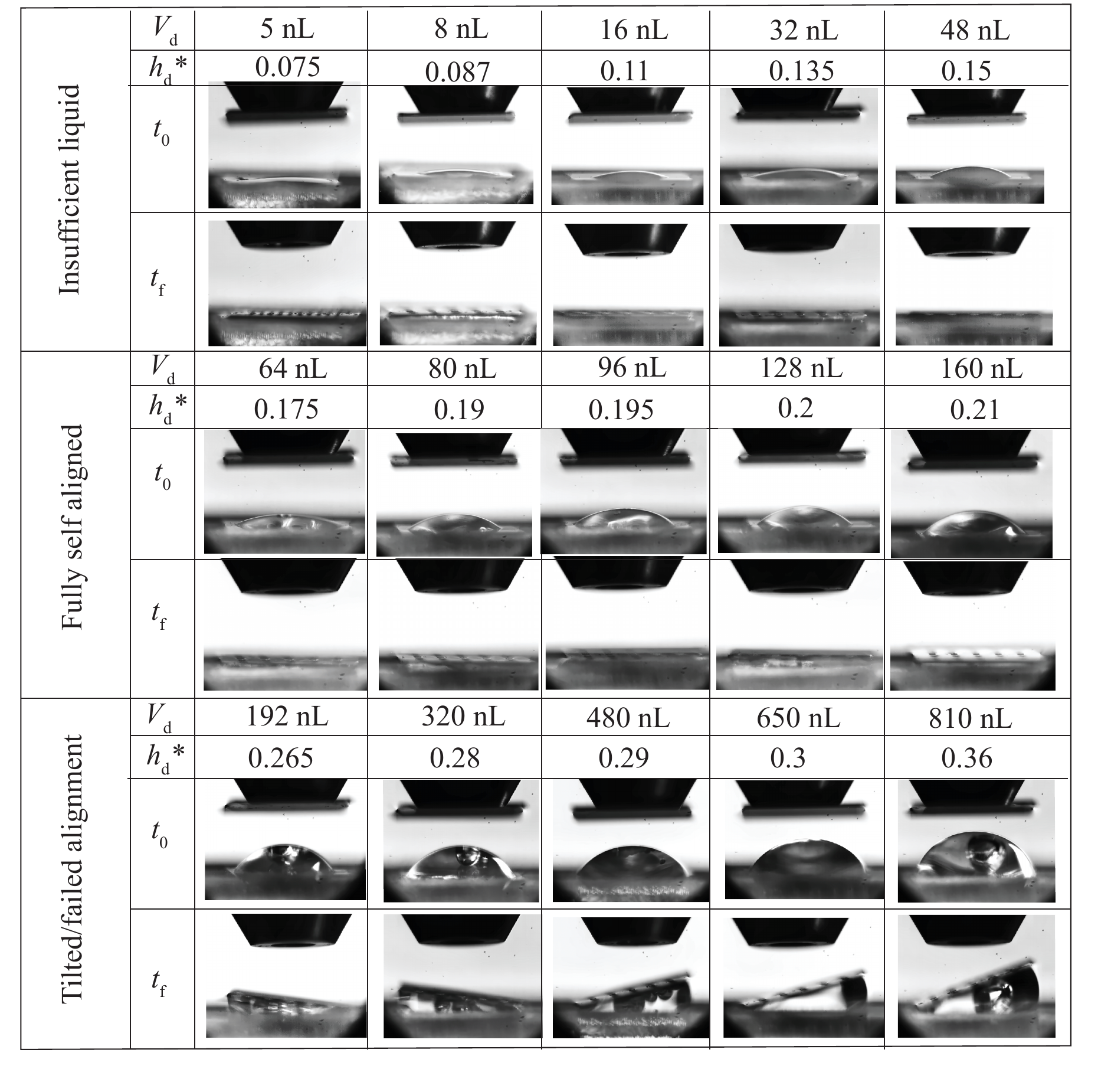}
    
   \caption{
Experimental initial ($t_0$) and final ($t_f$) configurations of chip
entrapment for droplet volumes ranging from $V_d=5$ to $810$~nL.
The corresponding dimensionless droplet heights,
$h_d^*=h_d/W_c$, are indicated for each condition.
Three distinct outcomes are observed. At low droplet heights
($h_d^*=0.075$--$0.110$), the available liquid is insufficient to
effectively entrap and align the chip. Intermediate droplet heights
($h_d^*=0.135$--$0.210$) result in successful self-alignment, with the
chip approaching a nearly horizontal final configuration. At larger
droplet heights ($h_d^*=0.265$--$0.360$), excessive liquid confinement
promotes chip tilting, leading to failed alignment and a persistently
inclined final state.
}

    \label{fig:Vdall}
\end{figure}

Figure~\ref{fig:Vdall} summarizes the experimentally observed transition from
insufficient liquid-mediated entrapment at low $h_d^*$, through a successful
alignment window at intermediate $h_d^*$, to persistent tilting at high
liquid confinement. Based on this result, $V_d=160$~nL
($h_d^*\approx0.21$) was selected for the subsequent investigations of
initial vertical gap and lateral offset.

\subsection{Effect of initial chip--droplet gap $g_0^*$}

The influence of the initial vertical separation was investigated at constant
$V_d=160$~nL ($h_d^*\approx0.21$). Because liquid contact occurs at the
droplet surface rather than at the receptor plane, the relevant geometric
parameter is the initial chip--droplet gap $g_0^*$ rather than the absolute
chip height $z_0$. The measured conditions span
$g_0^*=0.05$--$0.70$.

\begin{figure*}
    \centering
\includegraphics[width=0.7\textwidth]{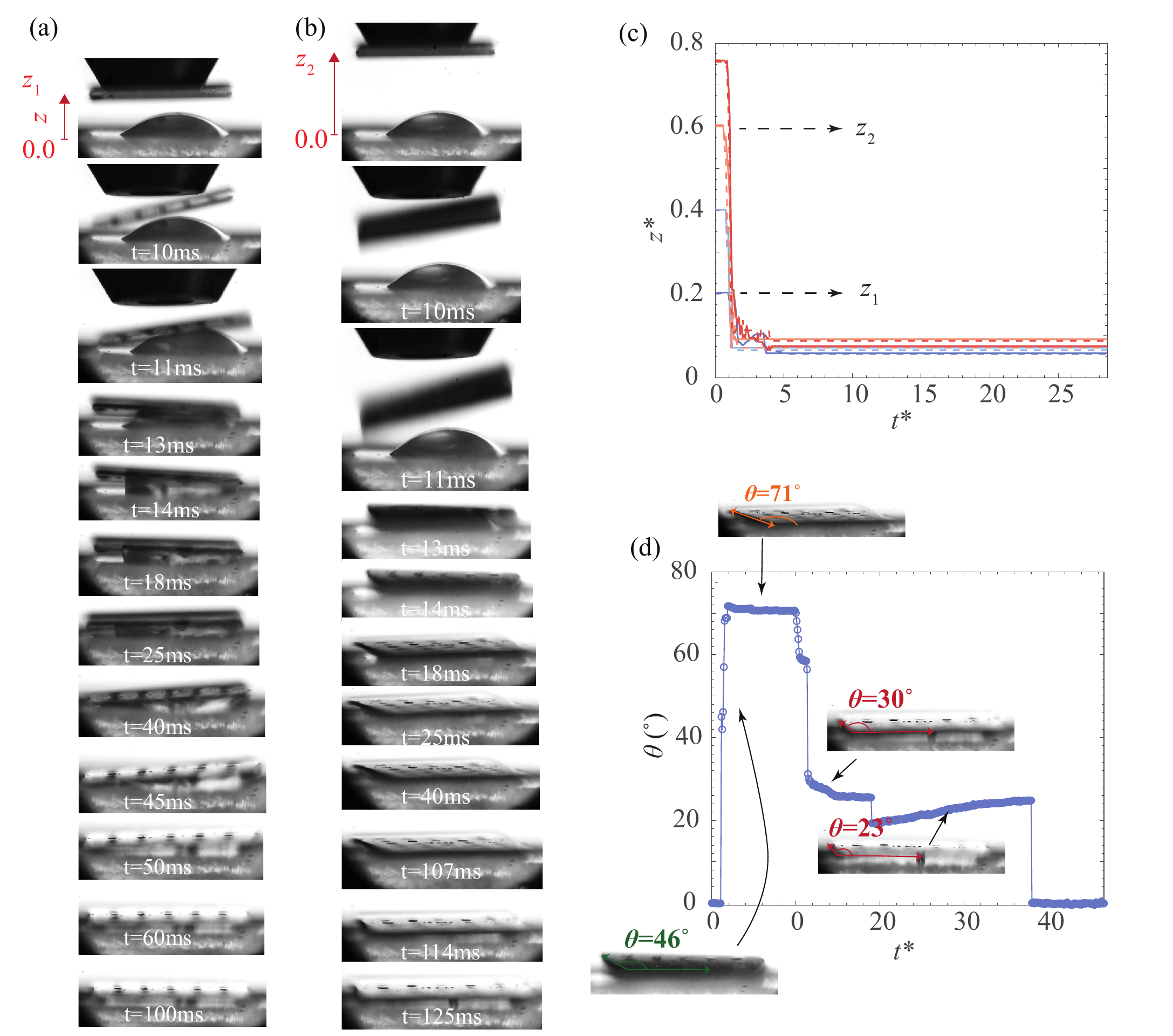}
    
  \caption{
Transient chip dynamics for varying initial chip--droplet gap $g_0^*$ at
constant $V_d=160$~nL ($h_d^*\approx0.21$) and $x_0^*=0$.
(a,b) Sequential experimental frames for representative small- and
large-gap conditions. The times indicated on the image sequences are
dimensional experimental times measured from the onset of chip release.
(c) Dimensionless vertical positions $z^*=z/W_c$ of the two chip edges as a
function of dimensionless time $t^*=t/t_\sigma$ for  $g_0^*=0.2$\protect\BlueTwoline, $0.4$ \protect\BlueFourline, $0.6$ \protect\RedThreeline, and $0.75$ \protect\RedTwoline. Solid and dashed curves represent the two chip edges.
(d) Representative evolution of the chip rotation angle $\alpha$ along vertical axis versus
$t^*$, illustrating the transient rotation following liquid contact and its
subsequent relaxation. Here, $W_c=2$~mm and $t_\sigma=10.5$~ms.
}

\label{fig:z0all}
\end{figure*}

Increasing $g_0^*$ modifies the transient landing dynamics by allowing the
chip to travel farther before interacting with the liquid interface.
Representative trajectories in Fig.~\ref{fig:z0all} show pronounced
transient vertical and tilting motion following contact. Despite these
differences in the transient response, the final alignment remains relatively
robust over part of the investigated gap range, whereas larger gaps can
increase the residual alignment error (Fig.~\ref{fig:epsilonz}b).


\subsection{Varying in-plane offset $x_0^*$}

\begin{figure*}
    \centering
\includegraphics[width=0.8\textwidth]{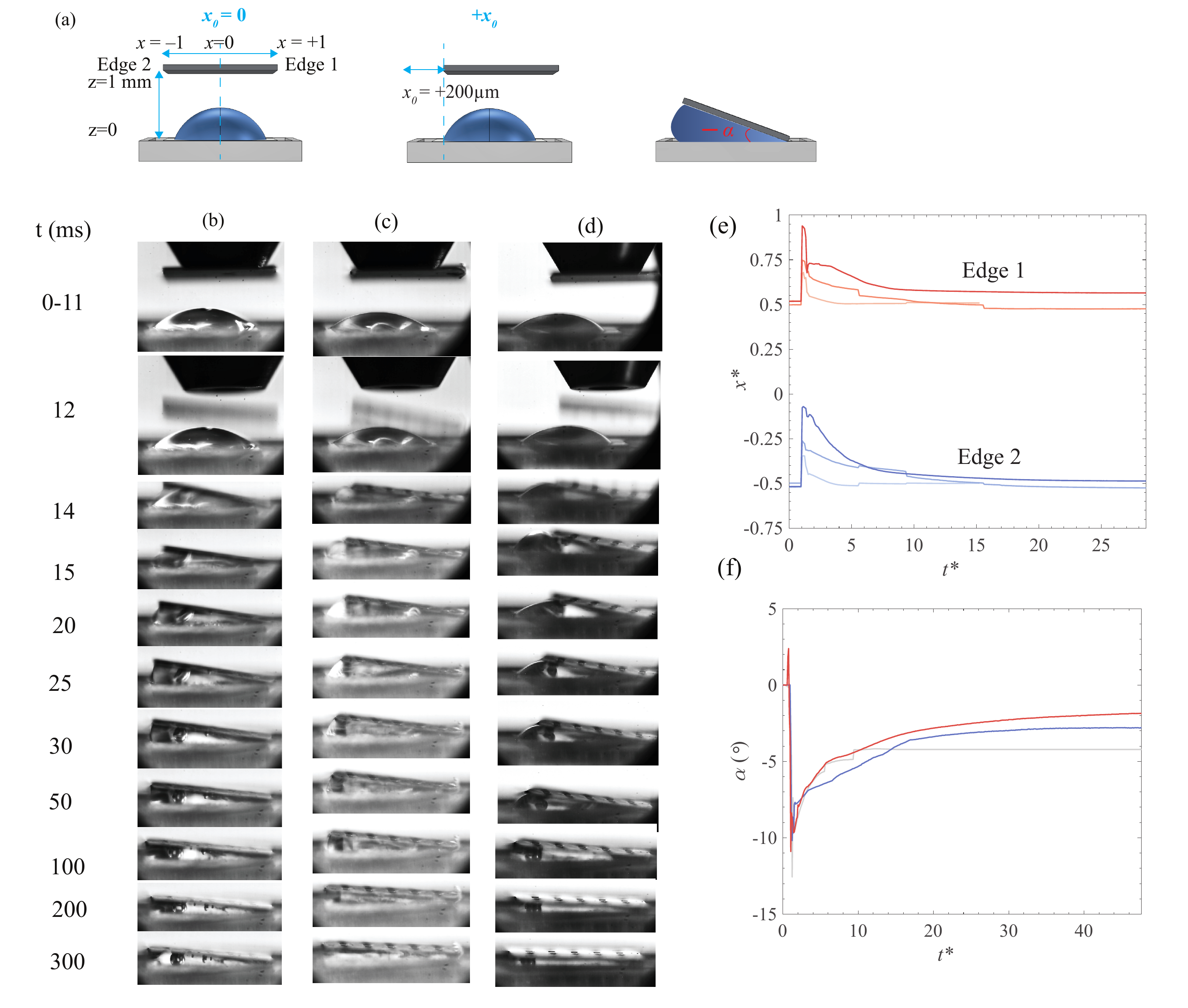}
    
\caption{
Transient dynamics of chip release and entrapment for varying initial
in-plane offsets at constant droplet volume $V_d=160$~nL
($h_d^*=0.210$) and release height $z_0=1$~mm.
(a) Schematic illustrating the definition of the initial lateral offset
$x_0$, with positive $x_0$ corresponding to displacement of the chip to the
right relative to the droplet center, and the chip inclination angle
$\alpha$. Sequential experimental frames show
(b) $x_0=+0.2$~mm ($x_0^*=0.10$),
(c) $x_0=+0.5$~mm ($x_0^*=0.25$), and
(d) $x_0=+1.0$~mm ($x_0^*=0.50$).
The times indicated beside the image sequences are dimensional experimental
times measured from the onset of chip release.
(e) Dimensionless lateral positions, $x^*=x/W_c$, of the two chip edges as
a function of dimensionless time $t^*=t/t_\sigma$ for $x_0 = +0.2$~mm (edge~1 \protect\RedOneline, edge~2 \protect\BlueThreeline), $x_0 = +0.5$~mm (edge~1 \protect\RedThreeline, edge~2 \protect\BlueTwoline), and $x_0 = +1.0$~mm (edge~1 \protect\RedTwoline, edge~2 \protect\BlueOneline).
(f) Evolution of the chip tilt angle $\alpha$ as a function of
$t^*$ for $x_0 = +1.0$~mm \protect\RedTwoline, $x_0 = +0.5$~mm \protect\BlueTwoline, and $x_0 = +0.2$~mm \protect\Grayline.
Here, $W_c=2$~mm is the chip width and $t_\sigma=10.5$~ms is the capillary
time scale.
}

    \label{fig:x0all}
\end{figure*}

The initial lateral offset $x_0^*$ shifts the chip center relative to the
droplet center and introduces asymmetric liquid contact. Tests were conducted
at $x_0^*=0.10$, $0.25$, and $0.50$, corresponding to dimensional offsets
$x_0=0.2$, $0.5$, and $1.0$~mm, respectively, at
$V_d=160$~nL ($h_d^*\approx0.21$). For the smallest offset ($x_0^*=0.10$), capillary interaction restores the chip toward the receptor center with relatively limited transient tilting.
Increasing the initial offset produces stronger asymmetric wetting and larger
transient lateral and rotational excursions (Fig.~\ref{fig:x0all}). Even for
$x_0^*=0.50$, substantial lateral correction is observed, demonstrating the
ability of the confined liquid interface to compensate for large initial
in-plane positioning errors.

\begin{figure*}
    \centering
\includegraphics[width=0.9\textwidth]{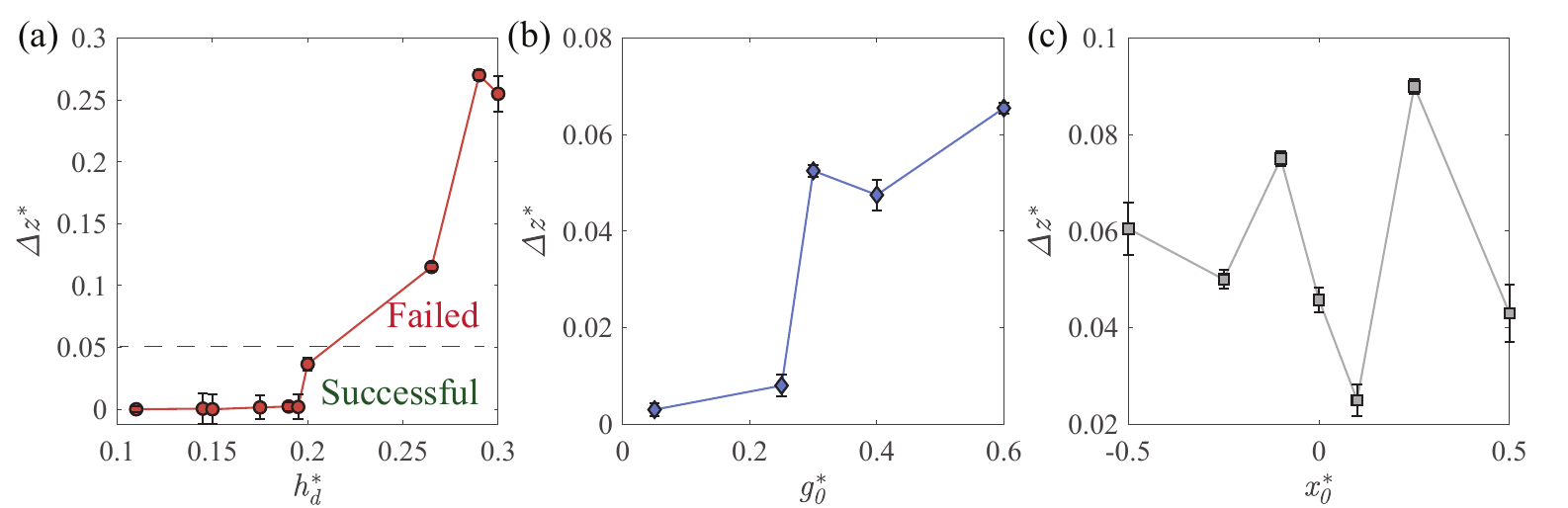}
    
   \caption{
Final normalized alignment error, $\Delta z^*=\Delta z/W_c$, as a function
of (a) dimensionless droplet height $h_d^*=h_d/W_c$,
(b) dimensionless initial chip--droplet gap $g_0^*=g_0/W_c$, and
(c) dimensionless initial lateral offset $x_0^*=x_0/W_c$.
Here, $\Delta z$ is the final vertical edge-to-edge height difference of the
chip and $W_c=2$~mm is the chip width. The dashed line in (a) indicates the
alignment criterion $\Delta z^*=0.05$, corresponding to
$\Delta z=100~\mu$m; configurations below this threshold are classified as
successfully aligned. Error bars represent the experimental variability,
and connecting lines are included as guides to the eye.
}

   \label{fig:epsilonz}
\end{figure*}

The combined effects of the three initial geometric parameters on the final
alignment error are summarized in Fig.~\ref{fig:epsilonz}. The normalized
error $\Delta z^*$ shows the strongest systematic dependence on liquid
confinement $h_d^*$: the chip remains within the successful-alignment
criterion at intermediate confinement but develops a rapidly increasing
residual inclination at larger $h_d^*$. Increasing the initial gap $g_0^*$
also increases the residual error beyond a critical range, although its
effect is weaker than that of liquid height. The response to lateral
offset $x_0^*$ is non-monotonic over the investigated conditions, indicating
that the final vertical alignment is influenced by the transient asymmetric
wetting path rather than by the magnitude of the lateral offset alone.
Overall, the results identify $h_d^*$ as the primary geometric parameter
governing the alignment window, while $g_0^*$ and $x_0^*$ primarily modify
the robustness and transient response of the process.

The operating window identified here is specific to the wetting conditions
of the investigated chip--receptor system and should therefore not be
interpreted as a universal range of $h_d^*$. For a more strongly wetting
receptor surface, for example with an equilibrium contact angle approaching
$0$--$10^\circ$, the same liquid volume would spread over a larger area and
form a lower droplet profile. This would modify the initial droplet geometry,
the subsequent wetting dynamics, and consequently the boundaries of the
stable-entrapment window. The relevant ranges of $h_d^*$, as well as the
associated wetting and alignment times, are therefore expected to depend on
the surface wettability in addition to the deposited liquid volume.

\section{Numerical model}

This works introduces a novel two-dimensional (2D) finite-element method model to capture both capillary chip entrapment and self-alignment dynamics. The model was designed and implemented using COMSOL Multiphysics
to complement the experimental observations and specifically provide qualitative insight
into the transient interfacial and fluid-dynamic mechanics governing chip entrapment at the liquid
interface. The computational geometry represents a cross-section through the
experimental system and consists of a silicon chip ($2\times0.1$~mm$^2$), a
$2$~mm-wide receptor, a water droplet, and the surrounding air.

The model is used as a reduced-order representation of the experimental
system rather than as a quantitative reproduction of the full
three-dimensional dynamics. In particular, the 2D formulation does not
resolve out-of-plane liquid redistribution, three-dimensional meniscus
curvature, asymmetric contact-line motion around the receptor perimeter, or
chip rotation about the vertical axis. The simulations are therefore used to
identify the interfacial mechanisms associated with different entrapment
outcomes, while the experimental observations remain the primary basis for
assessing the alignment process.

\subsection{Model description}

\begin{figure}
    \centering
    \includegraphics[width=0.5\textwidth]{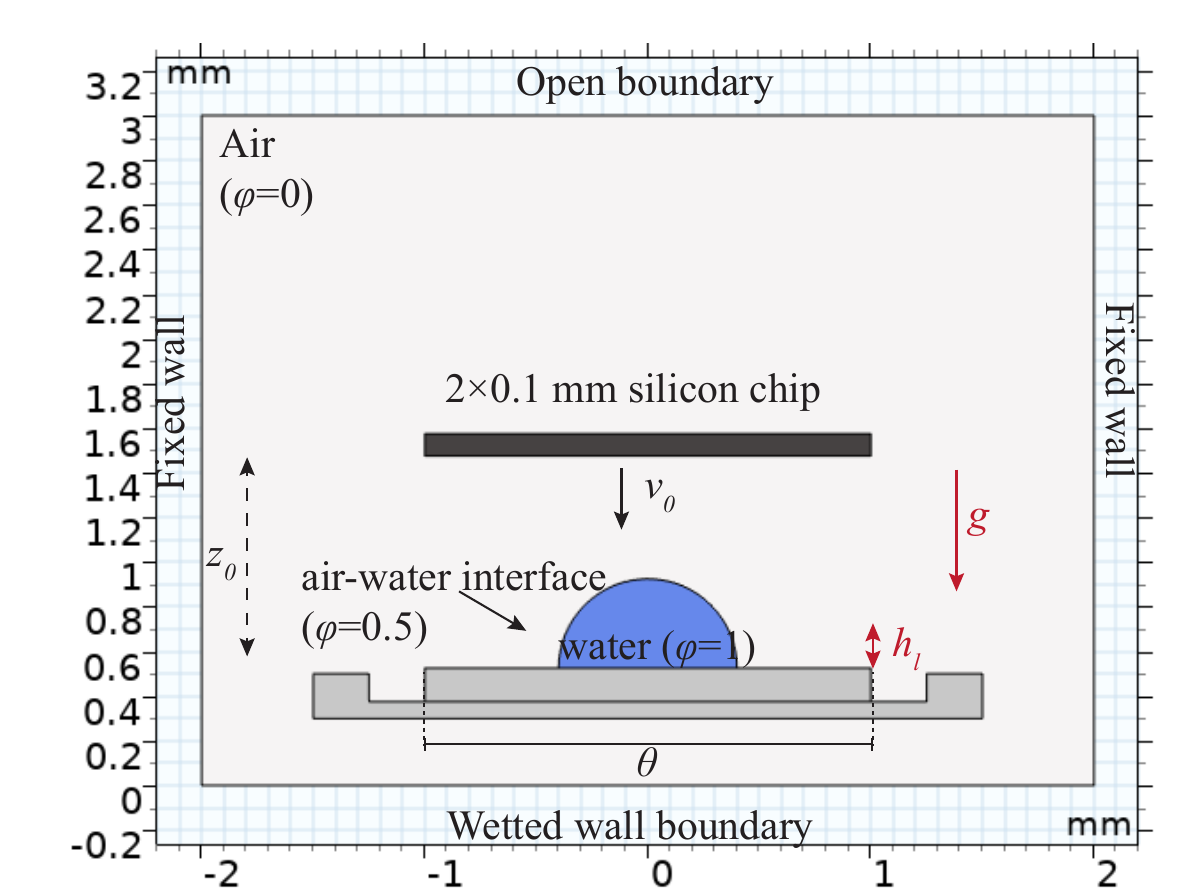}
    \caption{
    Computational domain of the reduced finite-element 2D chip--droplet model, showing the
    water droplet confined on the receptor, the silicon chip positioned above
    the liquid interface, and the surrounding air domain.}
    \label{fig:domain}
\end{figure}

Fig.~\ref{fig:domain} shows the computational domain. The model couples
incompressible laminar flow with a diffuse-interface Phase Field formulation
for the air--water interface and rigid-body chip motion through
fluid--structure interaction (FSI). An Arbitrary Lagrangian--Eulerian (ALE)
moving mesh accommodates the chip displacement and rotation. Surface tension,
viscous stresses, gravity, and the fluid stresses acting on the chip are
included in the coupled formulation.
 The Navier--Stokes equations were solved for incompressible flow:
\begin{equation}
\rho
\left(
\frac{\partial \mathbf{u}}{\partial t}
+\mathbf{u}\cdot\nabla\mathbf{u}
\right)
=
-\nabla p
+\eta\nabla^2\mathbf{u}
+\mathbf{F}_{st},
\qquad
\nabla\cdot\mathbf{u}=0,
\label{NS}
\end{equation}
where $\rho$ is the density, $\mathbf{u}$ the velocity field, $p$ the
pressure, $\eta$ the dynamic viscosity, and $\mathbf{F}_{st}$ the
surface-tension contribution.

The air--water interface was tracked using the Phase Field method based on the Cahn--Hilliard formulation implemented in COMSOL, where the phase-field variable $\phi$ distinguishes the two fluid phases. The mesh was locally refined in the droplet region and near the air--water interface using an extremely fine fluid-dynamics mesh, with a maximum element size of $0.0268$~mm, a maximum element growth rate of 1.05, and a curvature factor of 0.2. The diffuse-interface thickness parameter was $\epsilon_{\mathrm{pf}}=0.0626$~mm, corresponding to the mesh-dependent default value determined by COMSOL. The mobility tuning parameter was set to $\chi=1~\mathrm{m\,s\,kg^{-1}}$. In this formulation, the mixing-energy-density parameter and phase-field mobility are defined as $\lambda=3\epsilon_{\mathrm{pf}}\sigma/\sqrt{8}$ and $\gamma=\chi\epsilon_{\mathrm{pf}}^2$, respectively. The derivative of the external free-energy density was set to $\partial f/\partial\phi=0~\mathrm{J\,m^{-3}}$.

Wetting was prescribed using the \textit{Wetted Wall} boundary condition,
with an equilibrium contact angle of $\theta=40^\circ$ on the chip and
horizontal receptor surfaces. In the experiments, the contact line is
geometrically pinned at the sharp receptor edges according to the Gibbs
criterion, thereby restricting spreading beyond the receptor. Since this
edge-pinning mechanism is not explicitly resolved in the model, the receptor
edges were assigned a contact angle of $\theta=140^\circ$ to suppress
spreading beyond the receptor and approximate the experimentally observed
droplet retention. No-slip conditions were applied at the fluid--solid
boundaries, while the outer boundaries of the fluid domain were treated as
open boundaries. A pressure-point constraint was used to define the pressure
reference.

The model therefore represents the experimentally observed edge retention
through the prescribed wetting condition rather than an explicit
Gibbs-pinning formulation. Contact-angle hysteresis and dynamic contact-line
pinning are not explicitly included. Consequently, the model captures the
interface deformation and coupled fluid--chip response during entrapment but
does not reproduce all contact-line dynamics occurring at the sharp receptor
edges. This limitation is considered when interpreting the numerical results.

The silicon chip was treated as a rigid body with two translational degrees
of freedom and one rotational (tilting) degree of freedom about the
out-of-plane axis. Fluid stresses acting along the chip boundary are
transferred to the rigid body through the FSI coupling and determine its
translational and rotational motion together with gravity and inertia. No
solid--solid contact model was included. To represent the experimentally
observed release more closely, the simulations presented here were initialized
with a downward chip velocity of $v_{y,0}=-0.2~\mathrm{m\,s^{-1}}$ and a small
initial tilt of $\alpha_0=2^\circ$.

The fluid properties were
$\rho_w=998~\mathrm{kg\,m^{-3}}$ and
$\eta_w=1.0\times10^{-3}~\mathrm{Pa\,s}$ for water,
$\rho_a=1.20~\mathrm{kg\,m^{-3}}$ and
$\eta_a=1.81\times10^{-5}~\mathrm{Pa\,s}$ for air, with an
air--water surface tension of $\sigma=0.072~\mathrm{N\,m^{-1}}$.

The mesh was locally refined around the air--water interface and within the
thin liquid region between the chip and receptor. The Phase Field interface
was initialized before the transient calculation, after which the coupled
chip--fluid dynamics were solved using automatic time stepping.

\subsection{Numerical interpretation of chip entrapment}

The numerical configurations are reported using the same dimensionless
geometric quantities introduced for the experiments, allowing the simulated
liquid confinement to be compared on the basis of $h_d^*$ rather than raw
two-dimensional liquid area or dimensional height.
The simulations were used to examine how the confined liquid response changes
between successful and failed entrapment conditions. The numerical results
are interpreted qualitatively rather than as a quantitative validation of the
three-dimensional experiments.

\begin{figure*}
    \centering
    \includegraphics[width=1\textwidth]{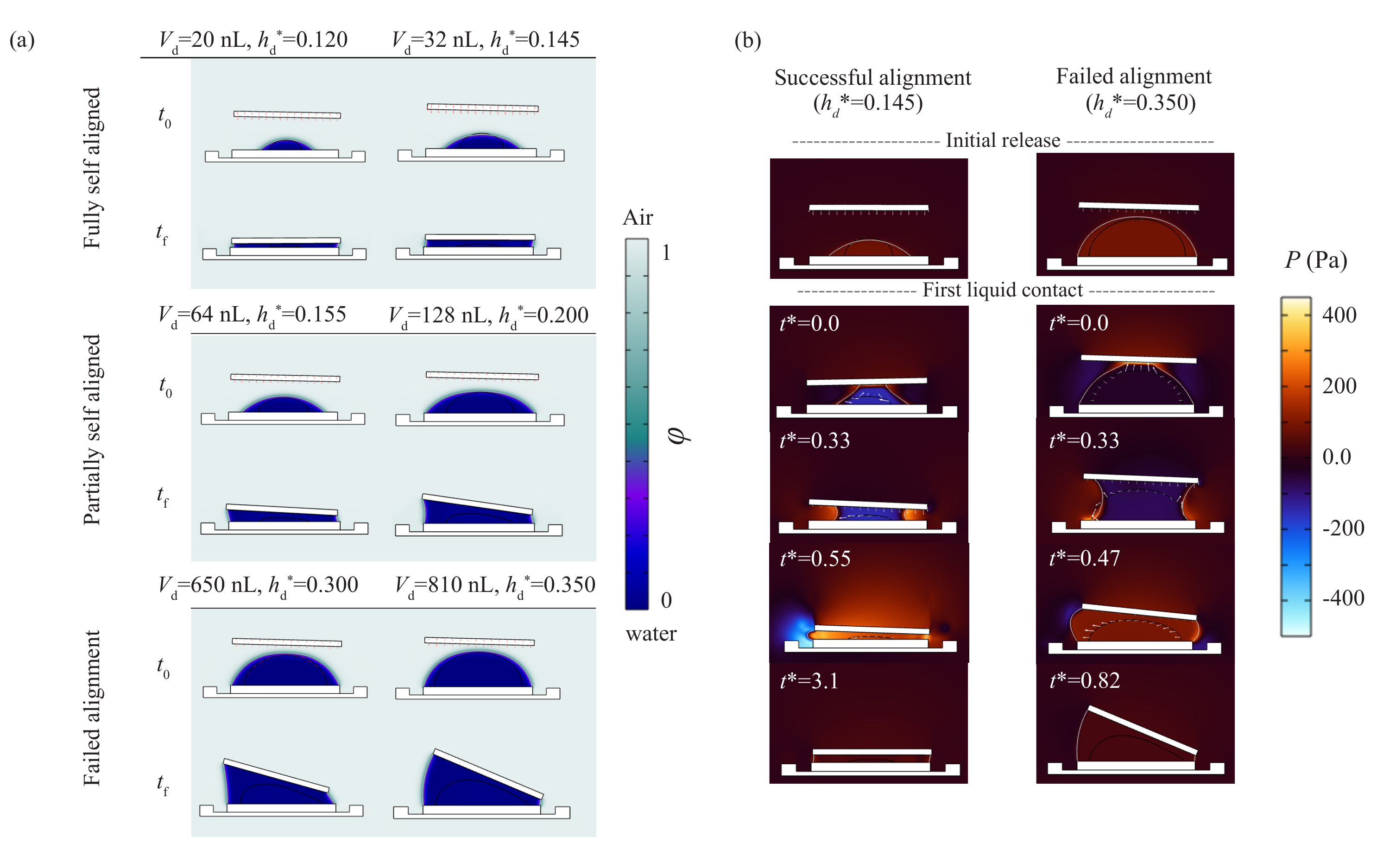}
    \caption{
    Numerical interpretation of droplet-assisted chip self-alignment.
    (a) Initial ($t_0$) and final ($t_f$) configurations for increasing
    droplet volumes, showing the transition from fully self-aligned
    ($V_d=20$ and $32$~nL), through partially self-aligned
    ($V_d=64$ and $128$~nL), to failed alignment
    ($V_d=650$ and $810$~nL). The corresponding dimensionless droplet
    heights, $h_d^*=h_d/W_c$, are indicated for each case. All simulations
    were initialized with the same downward release velocity,
    $v_{y,0}=-0.2~\mathrm{m\,s^{-1}}$, and initial chip tilt,
    $\alpha_0=2^\circ$.
    (b) Evolution of the fluid pressure field for representative successful
    ($h_d^*=0.145$) and failed ($h_d^*=0.350$) alignment cases. The chip is
    initially released above the droplet, followed by first liquid contact at
    $t^*=0$. Subsequent snapshots show the transient redistribution of the
    liquid and pressure beneath the chip as the system evolves toward either
    a nearly horizontal aligned state or a persistent tilted configuration.
    Representative times are selected independently for the two cases to
illustrate their different transient responses. Time is normalized using
$t^*=t/t_\sigma$, with $t_\sigma=10.5$~ms, consistent with the experimental
analysis. The phase-field variable $\phi$ identifies the water and air
phases.
    }
    \label{fig:Vdsim}
\end{figure*}

Fig.~\ref{fig:Vdsim}(a) compares the initial and final chip configurations
over a range of droplet volumes. For the smaller droplets
($V_d=20$ and $32$~nL), the chip approaches a nearly horizontal final
configuration. Increasing the droplet volume to $64$ and $128$~nL produces
a residual inclination, while the largest droplets ($V_d=650$ and
$810$~nL) result in strongly tilted final states. Expressing the droplet
geometry by the dimensionless height $h_d^*=h_d/W_c$ shows the same
progression with increasing liquid confinement. 
The transient pressure fields in Fig.~\ref{fig:Vdsim}(b) provide further
insight into this transition. A representative successful case
($h_d^*=0.145$) and failed case ($h_d^*=0.350$) are shown from initial
release through liquid contact and subsequent entrapment. Following first
contact, deformation of the interface and redistribution of the liquid
generate transient pressure gradients beneath the chip. In the successful
case, the liquid layer evolves toward a nearly symmetric configuration and
the chip becomes approximately horizontal. In the failed case, the liquid
distribution remains strongly asymmetric as the chip rotates, leading to a
persistent tilted configuration. The pressure field represents only one
component of the interfacial loading; surface-tension and contact-line forces
also contribute to the force and moment acting on the chip.

The numerical results reproduce the qualitative transition from nearly
horizontal to tilted cross-sectional configurations with increasing droplet
size, but differences from the experimental transient dynamics are expected.
In the experiments, the chip can approach the liquid with a finite
tilt and its release is assisted by a pulse of air flow, whereas the
present model represents the release by a prescribed initial downward
velocity and small tilt followed by gravity-driven motion. In
addition, the 2D formulation excludes out-of-plane liquid redistribution,
three-dimensional contact-line deformation and pinning, and out-of-plane
rotational modes. The numerical results are therefore used to support the
physical interpretation of the observed entrapment regimes rather than as a
quantitative validation of the complete three-dimensional process.

\section{Conclusion}

This study investigated dynamic droplet-mediated chip entrapment using experiments complemented by a reduced two-dimensional multiphysics model. The process is characterized in terms of the dimensionless droplet height $h_d^*$, initial chip--droplet gap $g_0^*$, and lateral offset $x_0^*$, providing a geometry-based description of how droplet geometry and initial chip presentation influence the transition from capture to stable entrapment. For the 2~mm chips investigated here, stable entrapment with successful final alignment is obtained over an intermediate droplet-height range of $0.135\leq h_d^*\leq0.210$. At lower droplet heights, insufficient liquid volume can prevent the establishment of a continuous wetted layer and lead to chip--receptor contact, whereas larger $h_d^*$ leads to unacceptable residual chip tilting. Accordingly, the final normalized edge-height difference $\Delta z^*$ increases markedly beyond the stable entrapment window. The initial chip position also influences the capture process. Variations in the initial vertical gap and lateral offset modify the transient response, while lateral offset can result in incomplete recovery toward the aligned state.

Importantly, the conditions that produce stable entrapment do not all provide the same process speed. Within the stable-entrapment regime, both the wetting time ($t_w$) and alignment time ($t_a$) increase with droplet height. Across the investigated stable range, $t_w$ increases from approximately $3$ to $28$~ms and $t_a$ from approximately $10$ to $200$~ms, demonstrating that smaller droplets within this regime enable substantially faster capture and alignment. Thus, droplet geometry determines not only whether a stable final state is reached, but also the time required to reach it. The reduced two-dimensional simulations provide qualitative insight into the transient interface deformation and pressure redistribution accompanying capture and relaxation, and reproduce the transition from nearly horizontal to tilted cross-sectional configurations. Quantitative differences from the
experiments are expected because the model does not resolve
three-dimensional liquid redistribution or explicit Gibbs type contact-line pinning at the receptor edges, and does not reproduce all features of the experimental pneumatic release.

The results demonstrate that reliable droplet-mediated chip
entrapment is governed by both droplet geometry and the conditions under
which the chip initially interacts with the liquid interface. A practical
operating window should therefore account not only for the final alignment
accuracy, but also for the dynamics of capture and the time required for
wetting and alignment. The operating window identified here is specific to
the present wetting conditions; changes in receptor wettability can alter
the initial droplet geometry and subsequent wetting dynamics and thereby
shift the boundaries for stable and rapid entrapment. Controlling these
geometrical and interfacial conditions provides a route toward both reliable
and rapid droplet-mediated microassembly.

\ack{The authors acknowledge the members of the project for the support and technical discussions. We acknowledge valuable discussions with Dr. Ir. Ron van Ostayen on numerical modeling.}\\

\data{ The data that support the findings of this
study are available upon reasonable request from the authors.}
\vspace{10pt}

\noindent
\textbf{Conflict of Interest}\\
\noindent
The authors declare no conflict of interest.

\funding{This work was financed by ITEC B.V. and co-financed by the Netherlands Enterprise Agency (RVO). }






\bibliographystyle{MSP}
\bibliography{cas-refs}

@article{srinivasan2002fluidic,
  title={Fluidic self-assembly of micromirrors onto microactuators using capillary forces},
  author={Srinivasan, Uthara and Helmbrecht, Michael A and Rembe, Christian and Muller, Richard S and Howe, Roger T},
  journal={IEEE Journal of Selected Topics in Quantum Electronics},
  volume={8},
  number={1},
  pages={4--11},
  year={2002},
  publisher={IEEE}
}

@article{park2024optimizing,
  title={Optimizing binding site spacing in fluidic self-assembly for enhanced microchip integration density},
  author={Park, Myeongho and Yoo, Bin and Hong, Myeonghwan and Cho, Daeun and Jeong, Yunjin and Park, Cheolheon and Kim, Jaemin and Ha, Tae-Min and Kim, Garam and Hong, Sang Jeen and others},
  journal={Micromachines},
  volume={15},
  number={3},
  pages={300},
  year={2024},
  publisher={MDPI}
}

@article{morris2005self,
  title={Self-assembly for microscale and nanoscale packaging: Steps toward self-packaging},
  author={Morris, Christopher J and Stauth, Sean A and Parviz, Babak A},
  journal={IEEE Transactions on Advanced Packaging},
  volume={28},
  number={4},
  pages={600--611},
  year={2005},
  publisher={IEEE}
}

@article{sato2003self,
  title={Self-alignment of microparts using liquid surface tension—behavior of micropart and alignment characteristics},
  author={Sato, Kaiji and Ito, Kentaro and Hata, Seiichi and Shimokohbe, Akira},
  journal={Precision engineering},
  volume={27},
  number={1},
  pages={42--50},
  year={2003},
  publisher={Elsevier}
}

@article{dubey2016fine,
  title={Fine pitch rapid heat self-aligned assembly and liquid-mediated direct bonding of Si chips},
  author={Dubey, Vikas and Derakhshandeh, Jaber and Beyne, Eric and Celis, Jean-Pierre and De Wolf, Ingrid},
  journal={IEEE Transactions on Components, Packaging and Manufacturing Technology},
  volume={6},
  number={6},
  pages={946--953},
  year={2016},
  publisher={IEEE}
}

@article{white1987macroscopic,
  title={Macroscopic and microscopic capillary length and time scales from field infiltration},
  author={White, I and Sully, MJ},
  journal={Water Resources Research},
  volume={23},
  number={8},
  pages={1514--1522},
  year={1987},
  publisher={Wiley Online Library}
}

@article{mastrangeli2017surface,
  title={Surface tension-driven self-alignment},
  author={Mastrangeli, Massimo and Zhou, Quan and Sariola, Veikko and Lambert, Pierre},
  journal={Soft Matter},
  volume={13},
  number={2},
  pages={304--327},
  year={2017},
  publisher={The Royal Society of Chemistry}
}

@article{chang2011self,
  title={Self-alignment in the stacking of microchips with mist-induced water droplets},
  author={Chang, Bo and Sariola, Veikko and J{\"a}{\"a}skel{\"a}inen, Mirva and Zhou, Quan},
  journal={Journal of Micromechanics and Microengineering},
  volume={21},
  number={1},
  pages={015016},
  year={2011}
}

@article{chang2016capillary,
  title={Capillary self-alignment of microchips on soft substrates},
  author={Chang, Bo and Zhou, Quan and Wu, Zhigang and Liu, Zhenhua and Ras, Robin HA and Hjort, Klas},
  journal={Micromachines},
  volume={7},
  number={3},
  pages={41},
  year={2016},
  publisher={MDPI}
}

@article{tsai2007self,
  title={Self-alignment of microchips using surface tension and solid edge},
  author={Tsai, C Gary and Hsieh, C Max and Yeh, J Andrew},
  journal={Sensors and Actuators A: Physical},
  volume={139},
  number={1-2},
  pages={343--349},
  year={2007},
  publisher={Elsevier}
}

@article{chang2011rh,
  title={RH a. Ras, M. Klonner, H. Lipsanen, and Q. Zhou,“Capillary-driven self-assembly of microchips on oleophilic/oleophobic patterned surface using adhesive droplet in ambient air,”},
  author={Chang, B and Sariola, V and Aura, S},
  journal={Applied Physics Letters},
  volume={99},
  number={3},
  pages={034104},
  year={2011}
}

@article{arutinov2014plane,
  title={In-plane mode dynamics of capillary self-alignment},
  author={Arutinov, Gari and Smits, Edsger CP and Albert, Pierre and Lambert, Pierre and Mastrangeli, Massimo},
  journal={Langmuir},
  volume={30},
  number={43},
  pages={13092--13102},
  year={2014},
  publisher={ACS Publications}
}

@article{arutinov2012capillary,
  title={Capillary self-alignment of mesoscopic foil components for sensor-systems-in-foil},
  author={Arutinov, Gari and Smits, Edsger CP and Mastrangeli, Massimo and Van Heck, Gert and van den Brand, Jeroen and Schoo, Herman FM and Dietzel, Andreas},
  journal={Journal of micromechanics and microengineering},
  volume={22},
  number={11},
  pages={115022},
  year={2012},
  publisher={IOP Publishing}
}

@article{chang2012surface,
  title={Surface-tension driven self-assembly of microchips on hydrophobic receptor sites with water using forced wetting},
  author={Chang, Bo and Shah, Ali and Routa, Iiris and Lipsanen, Harri and Zhou, Quan},
  journal={Applied Physics Letters},
  volume={101},
  number={11},
  year={2012},
  publisher={AIP Publishing}
}

@article{chang2014low,
  title={Low-height sharp edged patterns for capillary self-alignment assisted hybrid microassembly},
  author={Chang, Bo and Shah, Ali and Routa, Iiris and Lipsanen, Harri and Zhou, Quan},
  journal={Journal of Micro-Bio Robotics},
  volume={9},
  number={1},
  pages={1--10},
  year={2014},
  publisher={Springer}
}

@article{arutinov2015capillary,
  title={Capillary gripping and self-alignment: A route toward autonomous heterogeneous assembly},
  author={Arutinov, Gari and Mastrangeli, Massimo and Van Heck, Gert and Lambert, Pierre and Den Toonder, Jaap MJ and Dietzel, Andreas and Smits, Edsger CP},
  journal={IEEE Transactions on Robotics},
  volume={31},
  number={4},
  pages={1033--1043},
  year={2015},
  publisher={IEEE}
}

@article{terfort1997three,
  title={Three-dimensional self-assembly of millimetre-scale components},
  author={Terfort, Andreas and Bowden, Ned and Whitesides, George M},
  journal={Nature},
  volume={386},
  number={6621},
  pages={162--164},
  year={1997},
  publisher={Nature Publishing Group UK London}
}

@article{xiao2016heterogeneous,
  title={Heterogeneous integration of thin-film optical devices utilizing fluidic self-assembly and micro-pick-and-place technique},
  author={Xiao, Jing and Chaudhuri, Ritesh Ray and Seo, Sang-Woo},
  journal={IEEE Transactions on Components, Packaging and Manufacturing Technology},
  volume={6},
  number={8},
  pages={1283--1289},
  year={2016},
  publisher={IEEE}
}

@article{chang2015self,
  title={Self-transport and self-alignment of microchips using microscopic rain},
  author={Chang, Bo and Shah, Ali and Zhou, Quan and Ras, Robin HA and Hjort, Klas},
  journal={Scientific Reports},
  volume={5},
  number={1},
  pages={14966},
  year={2015},
  publisher={Nature Publishing Group UK London}
}

@article{walker2023self,
  title={Self-alignment of whole wafers using patterning for capillary forces},
  author={Walker, Ernest M and Emanuel, Ako and Hallen, Hans D},
  journal={Journal of Vacuum Science \& Technology B},
  volume={41},
  number={3},
  year={2023},
  publisher={AIP Publishing}
}

@article{park2014first,
  title={A First Implementation of an Automated Reel-to-Reel Fluidic Self-Assembly Machine},
  author={Park, Se-Chul and Fang, Jun and Biswas, Shantonu and Mozafari, Mahsa and Stauden, Thomas and Jacobs, Heiko O},
  journal={Advanced Materials},
  volume={26},
  number={34},
  pages={5942--5949},
  year={2014},
  publisher={Wiley Online Library}
}

@article{gao2013self,
  title={Self-alignment of micro-parts using capillary interaction: Unified modeling and misalignment analysis},
  author={Gao, ShiQing and Zhou, YouHe},
  journal={Microelectronics Reliability},
  volume={53},
  number={8},
  pages={1137--1148},
  year={2013},
  publisher={Elsevier}
}

@article{berthier2015stabilization,
  title={Stabilization of the tilt motion during capillary self-alignment of rectangular chips},
  author={Berthier, J and Brakke, KA and Mermoz, S and Fr{\'e}tigny, Christian and Di Cioccio, L},
  journal={Sensors and Actuators A: Physical},
  volume={234},
  pages={180--187},
  year={2015},
  publisher={Elsevier}
}

@article{berthier2010self,
  title={Self-alignment of silicon chips on wafers: A capillary approach},
  author={Berthier, J and Brakke, K and Grossi, F and Sanchez, L and Di Cioccio, L},
  journal={Journal of Applied Physics},
  volume={108},
  number={5},
  year={2010},
  publisher={AIP Publishing}
}

@article{berthier2013capillary,
  title={Capillary self-alignment of polygonal chips: a generalization for the shift-restoring force},
  author={Berthier, Jean and Mermoz, S{\'e}bastien and Brakke, Kenneth and Sanchez, Loic and Fr{\'e}tigny, Christian and Cioccio, L{\'e}a Di},
  journal={Microfluidics and nanofluidics},
  volume={14},
  number={5},
  pages={845--858},
  year={2013},
  publisher={Springer}
}

@article{van1999analytical,
  title={Analytical derivation of the self-alignment motion of flip chip soldered components},
  author={Van Veen, N},
  year={1999}
}

@article{meurisse2006squeeze,
  title={Squeeze effects in a flat liquid bridge between parallel solid surfaces},
  author={Meurisse, Marie-H{\'e}l{\`e}ne and Querry, Michel},
  year={2006}
}

@article{lambert2010spectral,
  title={Spectral analysis and experimental study of lateral capillary dynamics for flip-chip applications},
  author={Lambert, Pierre and Mastrangeli, Massimo and Valsamis, J-B and Degrez, G{\'e}rard},
  journal={Microfluidics and nanofluidics},
  volume={9},
  number={4},
  pages={797--807},
  year={2010},
  publisher={Springer}
}

@article{valsamis2013vertical,
  title={Vertical excitation of axisymmetric liquid bridges},
  author={Valsamis, J-B and Mastrangeli, Massimo and Lambert, Pierre},
  journal={European Journal of Mechanics-B/Fluids},
  volume={38},
  pages={47--57},
  year={2013},
  publisher={Elsevier}
}

@article{chafai2021two,
  title={Two-dimensional modelling of transient capillary driven damped micro-oscillations and self-alignment of objects in microassembly},
  author={Chafa{\"\i}, Adam and Vitry, Youen and Dehaeck, Sam and Gallaire, Fran{\c{c}}ois and Scheid, Beno{\^\i}t and Colinet, Pierre and Lambert, Pierre},
  journal={Journal of Fluid Mechanics},
  volume={910},
  pages={A6},
  year={2021},
  publisher={Cambridge University Press}
}

@article{wang2019effect,
  title={The effect of sharp solid edges on the droplet wettability},
  author={Wang, Zhanlong and Lin, Kui and Zhao, Ya-Pu},
  journal={Journal of colloid and interface science},
  volume={552},
  pages={563--571},
  year={2019},
  publisher={Elsevier}
}

@article{dyson1988contact,
  title={Contact line stability at edges: Comments on Gibbs’s inequalities},
  author={Dyson, DC},
  journal={The Physics of fluids},
  volume={31},
  number={2},
  pages={229--232},
  year={1988},
  publisher={American Institute of Physics}
}
\end{document}